\documentclass[10pt,conference]{IEEEtran}
\IEEEoverridecommandlockouts

\usepackage{cite}
\usepackage{amsmath,amssymb,amsfonts}
\usepackage{graphicx}
\usepackage{textcomp}
\usepackage[table]{xcolor}  

\definecolor{condone}{HTML}{9B5FB5}
\definecolor{condtwo}{HTML}{1B7F79}
\definecolor{condthree}{HTML}{D1741F}
\definecolor{condfour}{HTML}{4A6FA5}
\usepackage{booktabs}      
\usepackage{tabularx}      
\usepackage{url}

\usepackage{stfloats}

\newcolumntype{L}{>{\raggedright\arraybackslash}X}

\newcommand{\rqbox}[2]{%
  \par\smallskip\noindent
  \setlength{\fboxsep}{3pt}%
  \fcolorbox{black!55}{black!4}{\begin{minipage}{\dimexpr\columnwidth-2\fboxsep-2\fboxrule\relax}
    \small
    \textbf{Findings.} #1 \textbf{Implications.} #2
  \end{minipage}}\par\smallskip}

\usepackage[hidelinks]{hyperref}

\begin{document}

\title{When Skill Libraries Help Coding Agents: Lessons for Practice}

\author{\IEEEauthorblockN{Kishanthan Thangarajah}
\IEEEauthorblockA{\textit{Centre for Software Excellence} \\
\textit{Huawei Canada}\\
Markham, Canada \\
kishanthan.thangarajah1@huawei.com}
\and
\IEEEauthorblockN{Boyuan Chen}
\IEEEauthorblockA{\textit{Centre for Software Excellence} \\
\textit{Huawei Canada}\\
Markham, Canada \\
boyuan.chen1@huawei.com}
\and
\IEEEauthorblockN{Ahmed E. Hassan}
\IEEEauthorblockA{\textit{Queen's University} \\
Kingston, Canada \\
ahmed@cs.queensu.ca}}

\maketitle

\begin{abstract}
Coding agents increasingly use skill libraries for debugging, testing, and verification, but choosing or developing an effective library remains difficult. Popularity and published benchmark results do not establish whether a library will benefit a team's coding agents, while comprehensive evaluations require substantial effort. We propose a three-condition diagnostic approach for identifying potential limitations before broader evaluation. \textit{Routing} examines whether relevant skills reach the agent, \textit{adherence} examines whether the agent follows the prescribed workflow, and \textit{scope} examines whether verification covers task requirements. We implement the approach in a lightweight Python tool to support library adoption and new skill development. We investigate the approach through 54 settings across three libraries, three models, two agent harnesses, and three benchmarks. Although libraries substantially change agent behavior, only nine settings show statistically significant improvements in task resolution. Examining these outcomes through the three conditions reveals that significant gains occur in when all three are sufficiently supported. We further investigate whether the diagnosis guides targeted modifications to existing libraries. Strengthening routing or adherence changes agent behavior without significant resolution gains, whereas broadening verification scope improves resolution by 11.3\% over the original library on a bug-fixing benchmark. These findings provide practical guidance for identifying limitations in existing skill libraries and prioritizing improvements before broader evaluation or adoption.
\end{abstract}


\section{Introduction}
\label{sec:intro}

Coding agents use procedural instructions to guide how they approach software engineering tasks~\cite{agentreadmes,sweagent}. Skill libraries package these instructions into reusable procedures for activities such as debugging, writing tests, and verifying fixes~\cite{ecoskills,skillwild}. Teams can adopt these libraries without changing the underlying model or execution harness~\cite{skilluse}. Installing one, however, does not establish whether it will improve task resolution, motivating an assessment of potential limitations before adoption.

Teams often rely on popularity, library size, or published benchmark results when choosing a skill library~\cite{githubstars}. For example, the widely adopted Superpowers library has accumulated over 300,000 GitHub stars and over 27,000 forks~\cite{repo_sp,claudemarketplace}. However, popularity and library size do not establish effectiveness~\cite{skillsbench}. Published evaluations also show that a library's benefits can vary across models, harnesses, and tasks~\cite{skilluse,skillsbench,sweskillsbench,skillutility}. Comprehensive evaluations in a team's own environment require substantial effort, motivating earlier assessment of potential limitations.

Our motivating study illustrates why identifying a suitable skill library is difficult. We evaluated three widely adopted libraries using the same coding agent model, execution harness, and 500 tasks from SWE-bench Verified~\cite{swebench}. Without a library, the agent resolved 76.4\% of tasks. Adding Superpowers increased resolution to 89.2\%, a gain of 12.8 percentage points. In contrast, the other two libraries achieved 79.0\% and 78.6\%, neither showing a statistically detectable improvement over the baseline. The contrasting outcomes under identical conditions motivate examining how libraries influence agent behavior.

One way to examine agent behavior is to check whether agents follow a library's instructions~\cite{harnessif,adherencefactorial}. However, following instructions alone does not establish that a library improves task resolution. In our experiments, running a failing test before modifying source code is rare without a library but reaches 92\% of sessions with one. Yet this setting improves task resolution by only 0.6 percentage points over the baseline. Adherence alone is therefore insufficient. Diagnosis must also examine skill access and verification coverage.

To address this need, we propose a diagnostic approach that examines three conditions, routing, adherence, and scope, to identify potential limitations in skill libraries. We investigate the usefulness of this approach through 54 settings across three libraries, three models, two agent harnesses, and three benchmarks. We further examine whether the diagnosis can guide targeted improvements to existing libraries.

To examine the need for and usefulness of this diagnostic approach, we ask three research questions.
\begin{itemize}
\item \textbf{RQ1. Do skill libraries consistently improve task resolution?} No. Only nine of the 54 settings show statistically significant improvements. Libraries also change which tasks agents resolve, even when overall resolution remains similar.
\item \textbf{RQ2. Can the three diagnostic conditions help identify when skill libraries improve task resolution?} Significant improvements occur in eight of eleven settings where all three conditions are sufficiently supported, compared with only one of 43 settings where at least one condition is weak. These findings suggest that the conditions help identify settings where improvements are more or less likely.
\item \textbf{RQ3. Can the diagnosis guide improvements to existing skill libraries?} Targeted modifications show that improving routing or adherence changes agent behavior without statistically significant resolution gains, whereas broadening verification scope improves resolution by 11.3 percentage points over the original library on a bug-fixing benchmark.
\end{itemize}

\textbf{Contributions.} This paper makes three contributions. First, we propose a three-condition diagnostic approach that helps practitioners identify potential limitations in skill libraries. Second, we investigate its usefulness through 54 settings and targeted modifications to three existing libraries, distinguishing changes in agent behavior from improvements in task resolution. Third, we implement the approach in a lightweight Python tool that supports the assessment of existing skill libraries and the development of new skills using skill instructions and recorded agent executions. We release the tool, execution trajectories, task outcomes, condition measurements, and library modifications to support practical use and further investigation.

The rest of the paper is organized as follows. Section~\ref{sec:motivation} presents the motivating study, which motivates the three diagnostic conditions. Section~\ref{sec:diagnostic} introduces our proposed diagnostic approach, and Section~\ref{sec:setup} describes the experimental setup. Sections~\ref{sec:rq1}--\ref{sec:rq3} present the findings for the three research questions. Section~\ref{sec:discussion} discusses practical implications for adopting and developing skill libraries, followed by threats to validity in Section~\ref{sec:threats}, related work in Section~\ref{sec:related}, and the conclusion in Section~\ref{sec:conclusion}.

\section{Motivating Study}
\label{sec:motivation}

We examine whether popular libraries provide similar benefits under fixed execution conditions. We selected three widely adopted libraries based on their GitHub popularity, namely obra/superpowers (SP), mattpocock/skills (MT), and addyosmani/agent-skills (AD)~\cite{repo_sp,repo_mt,repo_ad}. We evaluated them using a commercial frontier model under its vendor's commercial harness on all 500 tasks from SWE-bench Verified~\cite{swebench}. This reflects a practical adoption decision in which a team compares libraries for an existing coding agent while keeping its model, harness, and tasks fixed.

\begin{figure}[t]
\centering
\includegraphics[width=0.95\columnwidth]{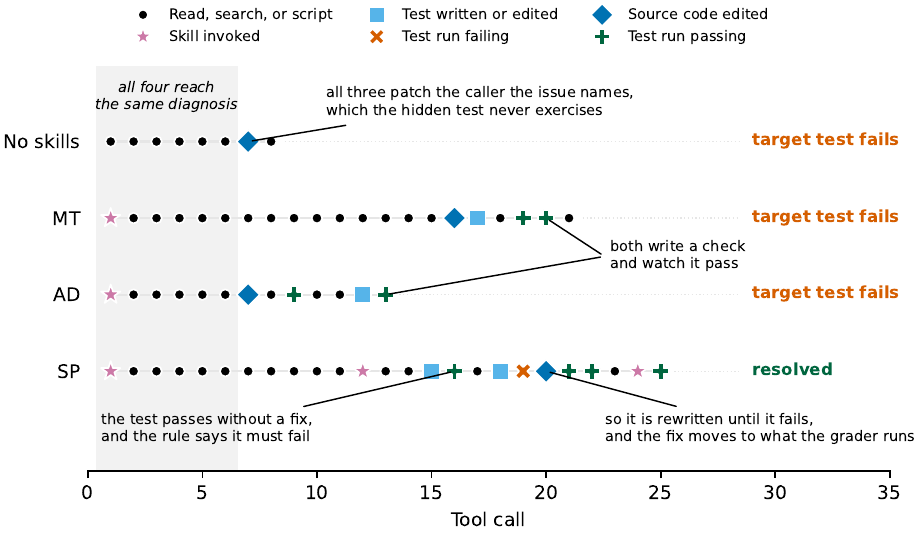}
\caption{One task, \texttt{pydata\_\_xarray-6938}, call by call in all four runs. All four reach the same diagnosis, so what separates them is what follows it. MT and AD both write a test and watch it pass, and both still fail the task. SP rewrites its test until it fails, and only then reaches the function the grader checks.}
\label{fig:sp-workflow}
\end{figure}

The three libraries produced substantially different outcomes. Without a library, the agent resolved 382 of 500 tasks (76.4\%). SP increased resolution to 89.2\%, a gain of 12.8 percentage points. In contrast, MT achieved 79.0\% and AD achieved 78.6\%, neither showing a statistically detectable improvement over the baseline. We therefore examine how the libraries guide agents through individual tasks. Figure~\ref{fig:sp-workflow} previews an example where all four runs reach the same diagnosis but produce different outcomes.

These differences are not readily explained by the instructions the libraries provide or the amount of work they induce. All three libraries include debugging and test-first skills that instruct agents to reproduce a failure before fixing it. They also increase execution effort, from a median of 10.5 tool calls without a library to 22 with AD, 26 with SP, and 27 with MT. AD even explicitly requires agents to write a test and observe it fail before proceeding, yet it provides little improvement in task resolution. Thus, neither available instructions nor execution effort alone explains the differences.

Our trajectory analysis reveals differences in whether agents reach the relevant instructions. Both SP and AD provide a test-first skill, but their debugging skills guide agents to it differently. SP explicitly refers to the test-first skill twice, including at the beginning of the fixing phase, and agents invoke it in 80\% of sessions. In contrast, AD mentions the skill only once within its guidance about test commands, and agents invoke it in just 11\% of sessions. Thus, having the appropriate skill does not ensure the agent reaches it.

Reaching the relevant skill does not guarantee that the agent performs the intended verification. MT invokes its entry skill in nearly every session but allows failure reproduction through either a test or a temporary script. Compared with SP, MT agents reproduce failures in scripts more often, in 66\% versus 36\% of sessions, but run a failing test before editing code less often, in 52\% versus 66\%. Although MT performs verification more often than AD, it achieves little resolution improvement.

Even when agents perform verification, their checks may miss task requirements. We examined nine tasks where SP and the baseline produced different outcomes, including five of the 35 tasks resolved only by SP and four that SP lost against the baseline. The example previewed earlier (Figure~\ref{fig:sp-workflow}) shows that all four runs reached the same diagnosis, but only SP resolved the task. MT and AD wrote tests that passed without exposing the underlying issue. SP also wrote a test that initially passed, but its instructions required the agent to observe a failure before proceeding. The agent revised the test until it exposed the faulty behavior, then fixed the code path evaluated by the benchmark. The performed checks therefore need not cover the required behavior.

The same pattern appears across the 35 tasks resolved only by SP. We compared literal values in agent-written tests with those in hidden grading tests as an indicator of verification coverage. SP's tests covered a median of 82\% of these values, compared with 21\% for MT and 18\% for AD. MT also ran a failing test before editing code in 60\% of these tasks but did not resolve them. Verification alone does not establish coverage of required behavior.

Together, these observations reveal different points where skill libraries may fail to provide their intended benefit. They motivate the three-condition diagnostic approach presented in the next section.

\section{Three-Condition Skill Diagnostic Approach}
\label{sec:diagnostic}

We propose the Three-Condition Skill Diagnostic Approach to assess existing libraries and develop new skills. It examines routing, adherence, and scope to identify potential limitations, providing evidence for further investigation rather than predicting task resolution.

\subsection{Diagnostic Conditions}
\begin{itemize}
\item \textbf{C1. Routing.} The agent reaches the relevant skill containing the instructions needed for the task.
\item \textbf{C2. Adherence.} The agent follows the prescribed verification workflow rather than proceeding directly to code changes.
\item \textbf{C3. Scope.} The agent's verification covers the requirements needed to complete the task.
\end{itemize}

The conditions form a diagnostic chain. An agent must reach instructions before following them, yet even followed instructions may produce verification that misses task requirements. We hypothesize that weakness in any condition can limit a skill library's benefit.

\subsection{Applying the Diagnosis}
\begin{figure}[t]
\centering
\includegraphics[width=\columnwidth]{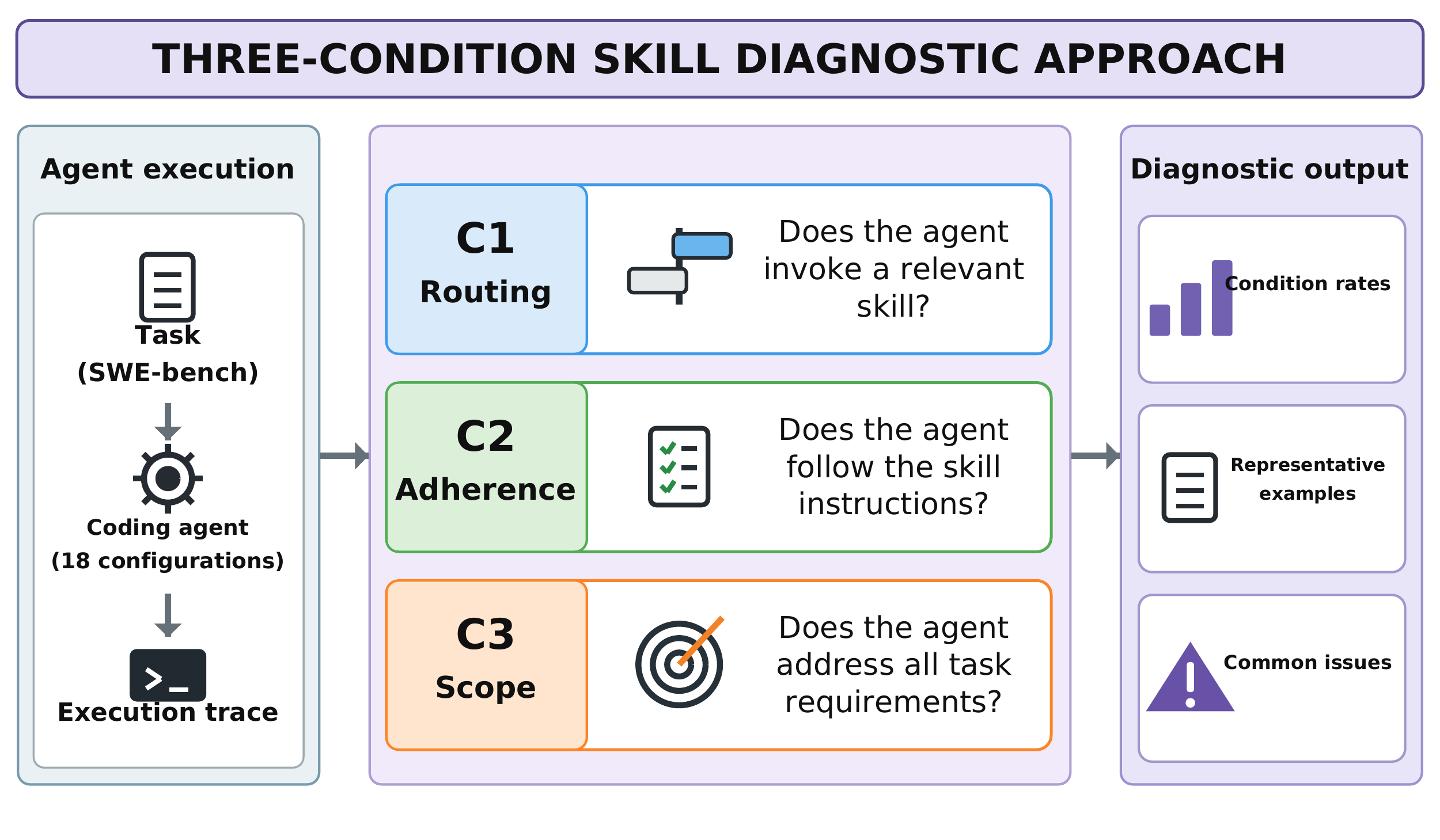}
\caption{Three-condition skill diagnostic workflow. Skill definitions, representative tasks, and execution traces provide evidence for assessing routing, adherence, and scope. The resulting diagnosis guides library refinement and further evaluation.}
\label{fig:diagnostic-workflow}
\end{figure}

Practitioners apply the diagnosis to representative tasks, skill definitions, and recorded executions (Figure~\ref{fig:diagnostic-workflow}). They examine skill invocation, prescribed verification, and coverage of task requirements. The results identify potential limitations for further investigation rather than providing a pass or fail decision.

Skill invocations and tool-call outputs provide evidence for routing and adherence. For scope, practitioners compare issue descriptions and acceptance criteria against recorded checks to find potentially uncovered requirements. A check's presence, however, does not establish adequate verification.

Our Python tool analyzes skill definitions and execution records, reporting diagnostic evidence, uncertainty, and potential limitations. It supports library assessment and new skill development without a full benchmark evaluation. The tool and documentation are available with our artifacts~\cite{artifact}.

\subsection{From Diagnosis to Improvement}
The diagnosis guides targeted changes. Weak routing suggests clearer skill descriptions and links, weak adherence suggests clarifying required steps, and weak scope suggests tracking requirements through verification. Practitioners can then reassess the observed limitation rather than modifying instructions indiscriminately.

We next examine the conditions' relationship with resolution and their use in guiding modifications.

\begin{figure*}[t]
\centering
\includegraphics[width=0.95\textwidth]{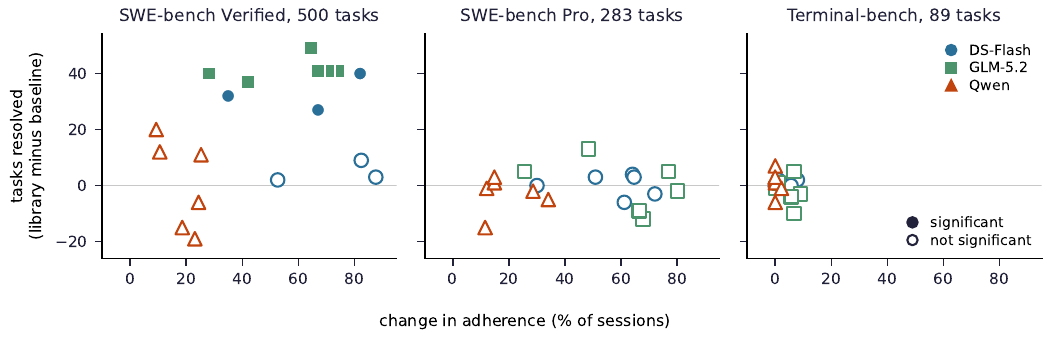}
\caption{Workflow adherence versus task resolution gains across 54 settings. Each point represents a skill library compared with its baseline without skills. Marker shapes and colors distinguish models, while filled markers indicate statistically significant improvements.}
\label{fig:adherence-payoff}
\end{figure*}

\section{Experimental Setup}
\label{sec:setup}

We investigate the proposed diagnostic approach using task outcomes and agent execution trajectories across different models, harnesses, and benchmarks.

\textbf{Benchmarks.} We evaluate the diagnostic approach using three benchmarks covering different software engineering tasks. SWE-bench Verified contains 500 human-validated software issues~\cite{swebench}. SWE-bench Pro provides more challenging repository-level tasks, from which we select 283 issues categorized as bug fixes~\cite{swebenchpro}. To examine whether the findings extend beyond bug fixing, we also use 89 tasks from Terminal-bench 2.1, covering command-line activities such as building software, configuring environments, and executing pipelines~\cite{terminalbench}. Together, these benchmarks cover different task types and requirements.

\textbf{Models, harnesses, and execution settings.} We select three open-weight models that vary in size and coding capability, GLM-5.2 (approximately 40B active parameters)~\cite{glm52modelcard}, DeepSeek-V4-Flash (DS-Flash, 13B active parameters)~\cite{deepseekv4}, and Qwen3.6-35B-A3B (Qwen, 3B active parameters)~\cite{qwen36modelcard}. We evaluate each model under two agent harnesses, a commercial agent harness (CH), version 2.1.73, whose identity cannot be disclosed due to organizational restrictions, and the open-source OpenCode (OC), version 1.18.18. Both harnesses provide tools for repository inspection, code modification, and command execution. This selection allows us to examine the diagnostic conditions across models with different computational scales and execution environments. All experiments were conducted between June and September 2026, with a maximum of two hours and 300 turns per task. We used consistent tool environments and execution settings across configurations, with web search disabled.

\textbf{Skill libraries.} We evaluate SP, MT, and AD using their published instructions without modifying their contents. Because these repositories evolve over time, we archive the versions used in our experiments and install the same version of each library across all settings. This prevents repository updates from confounding results across settings. The targeted modifications evaluated in RQ3 are the only exceptions, and each is compared directly against the corresponding unmodified library.

\textbf{Library deployment.} For each skill-library setting, we append an instruction to the task description directing the agent to use the installed library's skills, follow their prescribed workflow, and avoid proceeding directly to code changes. This instruction is kept consistent across settings apart from the library being referenced. The no-library baseline receives no corresponding instruction. Consequently, our comparisons measure the effect of deploying a library with its usage instruction rather than isolating the library contents alone. The exact instructions are included in the released execution trajectories.

\textbf{Experimental settings and measurements.} We evaluate three models across two harnesses and three benchmarks, resulting in 18 configurations. Each configuration represents a unique combination of model, harness, and benchmark. Within each configuration, we evaluate three skill libraries against the same no-library baseline. This produces 54 settings, where each setting represents one skill library evaluated under a specific configuration. Task resolution is measured using each benchmark's standard evaluation procedure. We operationalize the diagnostic conditions through skill invocation (C1), observing a failing test before the first source-code edit (C2), and benchmark grading-target count as a proxy for requirement breadth (C3). Agent actions are identified from recorded tool calls and their outputs. Our Python diagnostic tool implements these measurements for recorded executions. We also compare the targeted library modifications in RQ3 against their unmodified versions.

\textbf{Statistical analysis.} We assess differences in task resolution using McNemar's exact test~\cite{mcnemar}, which accounts for paired outcomes on the same tasks with and without a skill library. We apply the Benjamini--Hochberg correction~\cite{benjaminihochberg} to control the false discovery rate at $q=0.05$, treating each benchmark as a separate family. Because agent executions can vary across runs~\cite{agentrandomness}, we also examine execution trajectories to investigate how the diagnostic conditions relate to task-resolution outcomes.

\begin{figure*}[t]
\centering
\includegraphics[width=0.95\textwidth]{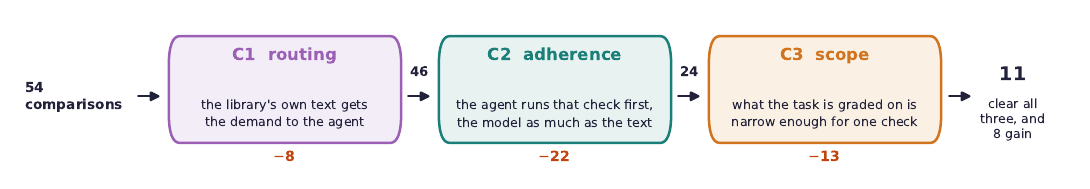}
\caption{Three diagnostic conditions associated with skill library effectiveness. Routing is skill invocation, adherence is following the workflow, and scope uses a single grading target as an exploratory proxy rather than a direct measure of coverage.}
\label{fig:chain}
\end{figure*}

\section{RQ1. Do skill libraries consistently improve task resolution?}
\label{sec:rq1}

We first examine whether adding a skill library consistently improves task resolution compared with using the same model and harness without a skill library. Across 54 settings, only nine show statistically significant improvements, all on SWE-bench Verified. None of the evaluated skill libraries produces a statistically significant improvement on SWE-bench Pro or Terminal-bench, and no setting shows a statistically significant decline. Yet similar overall resolution rates can hide substantial changes in which tasks succeed or fail. Every setting changes the outcome of at least 5\% of tasks, with a median of 20\%. Skill libraries also increase estimated input token usage by 1.1 to 2.9 times on SWE-bench Verified and SWE-bench Pro. These findings show why overall resolution scores alone provide limited guidance for adoption decisions. We therefore examine how skill libraries change agent behavior, where they improve task resolution, and how rescued and broken tasks affect overall gains.

\subsection{Following a library is not the same as benefiting from it}

We first examine how skill libraries change agent behavior. On both SWE-bench benchmarks, libraries substantially increase adherence to the prescribed workflow. Without a library, fewer than 9\% of sessions run a failing test before the first source-code edit, whereas adherence reaches 92\% with a library. Libraries also encourage failure reproduction before editing code, although verification after a fix is already common without them. Terminal-bench shows a different pattern, with failing tests before editing code occurring in at most 9\% of sessions. These results show that libraries can substantially change agent behavior, particularly on bug-fixing tasks.

However, greater adherence does not consistently translate into better task resolution. Figure~\ref{fig:adherence-payoff} shows changes in adherence on the horizontal axis and changes in task resolution on the vertical axis, both relative to the no-library baseline, across all 54 settings. On SWE-bench Pro, adherence increases by 11 to 80 percentage points, yet none of the libraries significantly improves resolution. Pearson's correlation coefficient~\cite{rodgers1988correlation} also shows that the relationship varies across benchmarks, with $r=+0.41$ on SWE-bench Verified, $+0.02$ on SWE-bench Pro, and $-0.28$ on Terminal-bench. Even on SWE-bench Verified, higher adherence does not consistently produce larger gains within the same model. These findings show that adherence alone cannot reliably indicate whether a skill library will improve task resolution.

\subsection{Where libraries improve resolution}

The significant improvements are concentrated in specific settings. On SWE-bench Verified, all nine significant gains occur with GLM-5.2 under either harness or DS-Flash under CH. None of the skill libraries significantly improves resolution with Qwen3.6-35B-A3B, despite using the same benchmark tasks. The results also differ between harnesses for DS-Flash, with gains under CH but no detectable improvement under OC. These differences show that a library's effectiveness depends on the model, harness, and tasks rather than on the library alone.

Baseline performance alone does not explain these differences. Under CH on SWE-bench Verified, GLM-5.2 resolves 66\% of tasks without a library, compared with 63\% for Qwen. Despite these similar baselines, the three libraries improve GLM-5.2 by approximately 8 to 10 percentage points, while Qwen's changes range from $-4.1$ to $+2.6$ points. SP also produces similar gains with DS-Flash and GLM-5.2 under CH, at 8.0 and 8.2 points, despite their different models. These results suggest that neither baseline performance nor model choice alone is sufficient to explain when a library improves task resolution.

\subsection{Rescued and broken tasks explain small net gains}

A small overall improvement can hide substantial changes in individual task outcomes. To understand these changes, we examine which tasks skill libraries help or harm. A library rescues a task when it resolves an issue the baseline failed, and breaks a task when it fails an issue the baseline resolved. These opposing effects can produce small net gains even when many task outcomes change. With DS-Flash under OC on SWE-bench Verified, the libraries rescue 31 to 42\% of baseline failures while breaking only 2 to 3\% of baseline successes. However, this baseline already resolves 90.4\% of tasks, leaving few failures to rescue. Consequently, overall improvements remain below 2 percentage points despite substantial changes in individual outcomes.

Qwen shows a different pattern. Across its two harness configurations on SWE-bench Verified, libraries break 11 to 21\% of baseline successes while rescuing only 23 to 30\% of baseline failures. Compared with the other models, Qwen has lower rescue rates and higher break rates. One possible explanation is difficulty following complex workflows. Under CH, our trajectory analysis shows that most tasks broken by the libraries involve agents starting the prescribed workflow but abandoning it before completing verification. RQ2 provides further evidence of weaker adherence and fewer skill invocations for Qwen, suggesting that model capability may influence whether agents complete the procedures introduced by a skill library. Although none of these comparisons shows a statistically significant decline, the results illustrate how libraries can introduce failures while also helping previously unsuccessful tasks.

Across twelve SWE-bench Verified settings involving GLM-5.2 and DS-Flash, skill libraries rescue approximately one-third to two-thirds of baseline failures while breaking 2 to 11\% of baseline successes. Despite these substantial rescue rates, overall gains vary because configurations differ in the number of failures available to rescue and successes at risk. This shows why task-level outcomes provide information that aggregate resolution scores alone can conceal.

\rqbox{Skill libraries do not consistently improve task resolution. Only nine of 54 settings show statistically significant gains, all on SWE-bench Verified. Although none shows a significant decline, libraries frequently change which tasks succeed or fail. Their benefits vary across models, harnesses, and tasks.}{Practitioners should not rely on popularity or published performance alone when selecting a skill library. They should examine how a library affects agent behavior and individual task outcomes in their intended environment. These observations can reveal potential limitations that warrant further diagnosis before broader evaluation or adoption.}

\begin{figure*}[t]
\centering
\includegraphics[width=0.95\textwidth]{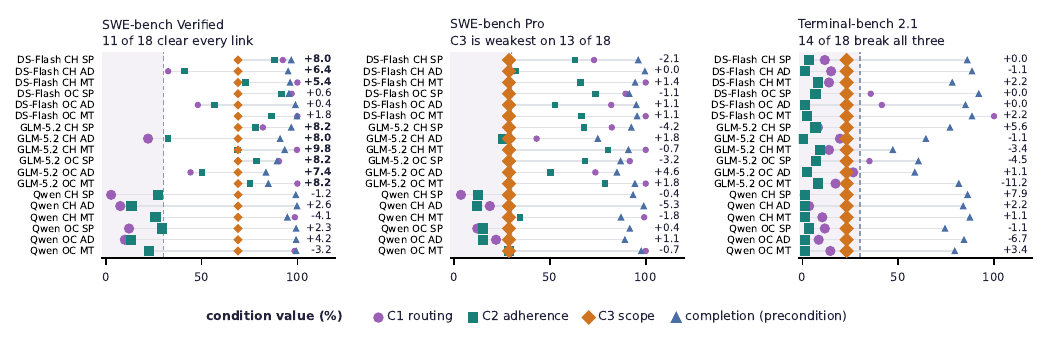}
\caption{Routing, adherence, scope, and resolution gains across 54 settings. Each row represents one skill-library setting, grouped by benchmark. Shading marks condition values below the 30\% threshold, while significant resolution gains are highlighted.}
\label{fig:profiles}
\end{figure*}

\section{RQ2. Can the three diagnostic conditions help identify when skill libraries improve task resolution?}
\label{sec:rq2}

RQ1 shows that skill libraries can substantially change agent behavior without consistently improving task resolution. We use our Python diagnostic tool to measure routing, adherence, and scope across 54 settings and examine how these conditions relate to task-resolution outcomes. We first investigate their relationship with resolution gains across models, harnesses, and benchmarks, then examine individual task outcomes. Finally, we identify specific limitations that motivate the targeted library modifications evaluated in RQ3.

\subsection{Diagnostic conditions and resolution gains}

We first examine whether the three conditions help distinguish settings with and without significant resolution gains. Figure~\ref{fig:chain} summarizes how the 54 settings progress through the conditions, while Figure~\ref{fig:profiles} shows their measurements across settings. For each setting, we measure the percentage of tasks meeting each condition's operational criterion. We classify a condition as weak when this percentage falls below an exploratory threshold of 30\%. Only one of 43 such settings shows a statistically significant improvement, compared with eight of eleven settings where all three conditions exceed the threshold. These results suggest that examining the conditions together helps identify potential limitations, but weak conditions do not rule out improvements, nor do sufficiently supported conditions guarantee them.

To examine whether this pattern depends on the selected cutoff, we repeat the analysis at thresholds of 10\%, 20\%, 30\%, and 50\%, following sensitivity-analysis principles~\cite{steegen2016multiverse}. No setting with a weak condition shows a significant improvement at 10\% or 20\%, compared with one at 30\% and three at 50\%. The pattern therefore persists across thresholds, although the cutoff remains exploratory rather than an established requirement for effective skill use.

Because settings within the same configuration share benchmark tasks and a no-library baseline, we also examine the results at the configuration level. None of the 14 configurations with a weak condition shows a significant improvement, compared with three of the four configurations where all three conditions are sufficiently supported. Fisher's exact test~\cite{fisherexact} indicates a significant association. However, all four configurations supporting the three conditions belong to SWE-bench Verified, so the observed association may also reflect benchmark differences.

The diagnostic conditions help identify settings where improvements are less likely, but do not predict the size of those improvements. Among the eight improving settings where all three conditions exceed the threshold, adherence ranges from 40.9\% to 88.0\%, while resolution gains range from 5.4 to 9.8 percentage points. Thus, stronger adherence does not necessarily produce larger gains once the condition is sufficiently supported.

\subsection{Task-level evidence for the diagnosis}

We next examine how the diagnostic conditions relate to individual task outcomes. Across 15,006 task-library observations, each condition is associated with more rescued tasks and fewer broken tasks. When routing holds, the rescue rate is 5.5 percentage points higher and the break rate 4.0 points lower. For adherence, the differences are 10.8 and 8.4 points, while for scope they are 12.8 and 6.4 points. These results suggest that the conditions help identify limitations associated with both missed opportunities to resolve tasks and regressions on previously successful tasks. Completion is also associated with outcomes, with a 12.6-point higher rescue rate and a 32.1-point lower break rate, but depends on agent execution rather than library content.

Scope requires careful interpretation because tasks with a single grading target are generally easier. Without a library, agents fail 27.4\% of single-target tasks, compared with 46.8\% of multiple-target tasks. We therefore examine target counts within each benchmark. SWE-bench Verified contains 345 single-target and 155 multiple-target tasks, while the corresponding counts for SWE-bench Pro tasks with published target information are 77 and 189. This comparison accounts for benchmark differences, although target count remains a proxy rather than a direct measure of verification coverage.

\subsection{Diagnosing limitations for improvement}

The diagnosis reveals different limitations across execution settings. On SWE-bench Verified, Qwen runs a failing test before its first source edit in only 13--29\% of sessions, compared with 32--92\% for the other models using the same libraries. Qwen also makes approximately half as many skill calls per session, suggesting that model capability may affect how agents follow skill workflows. On Terminal-bench, adherence remains below 10\% in all 18 settings. Since many tasks are not bug fixes, the prescribed test-first workflow may not be appropriate for them.

Scope emerges as a potential limitation on SWE-bench Pro and Terminal-bench, where only 28.9\% and 23.0\% of tasks with published target information have a single grading target. On SWE-bench Pro, routing and adherence are sufficiently supported in 12 of 18 settings, yet no library significantly improves task resolution. This suggests that reaching and following skill instructions may provide limited benefit when the prescribed verification does not adequately address tasks with multiple requirements.

Routing presents a different limitation for AD. Although agents frequently enter its debugging workflow, only 22\% of sessions invoke the related test-first skill. This suggests that the connections between skills may affect whether agents reach the instructions needed for verification. Improving these connections could address the routing limitation, although reaching the skill would not necessarily ensure better task resolution.

\begin{figure*}[t]
\centering
\includegraphics[width=0.95\textwidth]{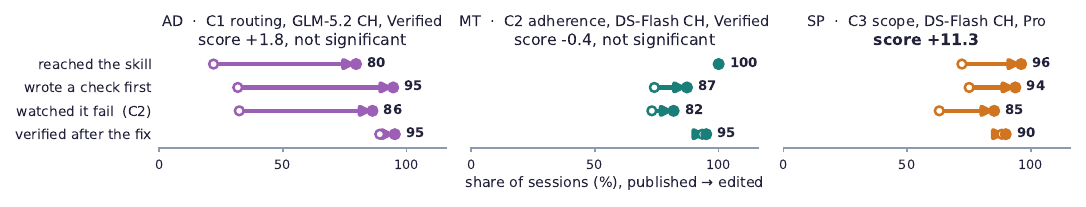}
\caption{The three repairs, one panel each. The four steps are the workflow the libraries prescribe, measured consistently for each library variant. Above each panel is the resolution change of the modified library relative to its original version. Colors denote the corresponding conditions in Figure~\ref{fig:chain}.}
\label{fig:repairs-profile}
\end{figure*}

These findings motivate three cases for investigating targeted improvements. AD provides a case of weak routing, where agents rarely invoke the related test-first skill. MT provides a contrasting case where adherence is already relatively strong, allowing us to examine whether strengthening it further adds benefit. SP provides a case where broader verification may matter, particularly on SWE-bench Pro tasks with multiple grading targets. We investigate these cases in RQ3 to examine whether modifications informed by the diagnosis improve agent behavior and task resolution.

\rqbox{Routing, adherence, and scope provide complementary diagnostic evidence about skill-library effectiveness. Significant improvements occur in eight of eleven settings where all three conditions are sufficiently supported, compared with one of 43 where at least one is weak. Each condition is also associated with more rescued tasks and fewer broken tasks. The diagnosis reveals different potential limitations across libraries and execution settings.}{Practitioners can use these conditions to identify where a library's workflow may need attention. Weak routing suggests improving access to relevant skills, weak adherence suggests examining how instructions are followed, and inadequate verification scope suggests tracking task requirements more explicitly. These observations can guide targeted modifications rather than strengthening every instruction indiscriminately.}

\section{RQ3. Can the diagnosis guide improvements to existing skill libraries?}
\label{sec:rq3}

RQ2 identifies different limitations that can guide skill-library improvements. We investigate three targeted modifications, addressing weak routing in AD, strengthening already supported adherence in MT, and broadening verification in SP. These cases allow us to examine whether modifying a diagnosed limitation changes agent behavior and improves task resolution, and whether strengthening an already supported condition provides additional benefit. Figure~\ref{fig:repairs-profile} summarizes the behavioral changes and resolution outcomes.

\subsection{A large change in behavior need not change the score}

AD provides a test-first skill, but its debugging skill does not direct agents to it. Only 22\% of sessions invoke the test-first skill, although 77\% of sessions that reach it run a failing check first. To address this routing limitation, we add a reference to the test-first skill at the ``Fix the Root Cause'' step of the debugging skill. We evaluate the modification using GLM-5.2 under CH on all 500 SWE-bench Verified tasks. The control contains the same twelve skills invoked in the original runs but omits the new reference. The remaining skills had not been invoked in those runs, and the entry debugging skill is identical in the modified and control configurations. This comparison examines whether explicitly connecting the two skills changes the agent's next step.

The modification increases routing from 22\% to 80\% and adherence from 32\% to 86\%. On the 454 tasks with results available for all three variants, modified AD improves resolution by 9.7 percentage points over the no-library baseline, compared with 7.9 points for the control library. The additional 1.8-point gain is not statistically significant. Modified AD and the control library differ on only 52 task outcomes, giving 80\% power to detect a 4.5-point difference. These results show that improving weak routing can substantially change agent behavior without a detectable additional resolution gain. AD already improves resolution despite weak routing, suggesting that routing was not the principal limitation in this configuration.

We next examine whether strengthening an already supported condition provides additional benefit. MT allows agents to reproduce a failure using a temporary script rather than requiring a failing test. We modify its entry skill to require a failing test before source-code changes and evaluate it using DS-Flash under CH on SWE-bench Verified. The original library achieves 73\% adherence and improves resolution by 5.4 percentage points over the baseline. The modification increases adherence to 81.8\%, but changes resolution by only $-0.4$ percentage points relative to the original library, with no statistically significant difference. The 477-task comparison has 83\% power to detect a 5-point difference. Together with the AD results, this shows that strengthening routing or adherence can change agent behavior without necessarily improving task resolution.

\begin{figure}[t]
\centering
\includegraphics[width=0.95\columnwidth]{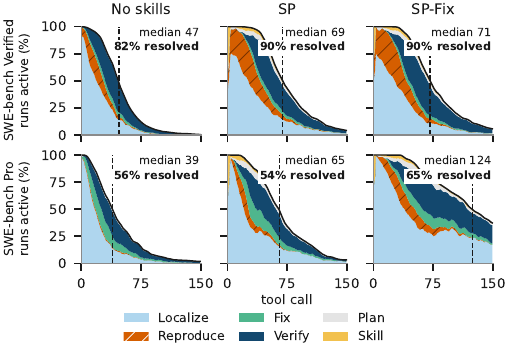}
\caption{What the agent spends its session doing, DS-Flash under CH on SWE-bench Verified and Pro. Each band is the share of runs still active at that call and in that phase, while the dashed line marks median session length.}
\label{fig:phase-profile}
\end{figure}

\begin{figure}[t]
\centering
\includegraphics[width=0.95\columnwidth]{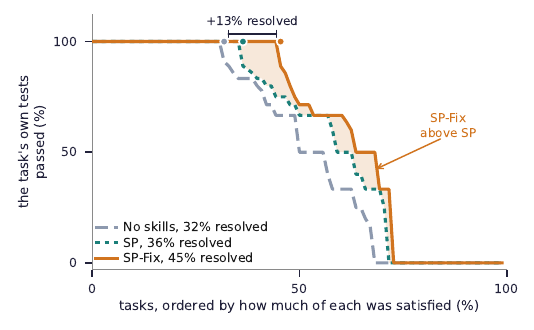}
\caption{Terminal-bench tasks ordered by how much of each task the submission satisfied. Only a full pass resolves a task. The edited library's curve remains above the published library's curve.}
\label{fig:terminal-scope}
\end{figure}

\subsection{Repairing a broken condition pays where it matters}

RQ2 identifies verification scope as a potential limitation on SWE-bench Pro, where many tasks have multiple grading targets. To address this limitation, we modify SP's entry skill to identify the requirements a fix must satisfy before implementation and track them through testing and verification. We call this modification SP-Fix. The model, harness, and task environment remain unchanged. SP-Fix does not change the benchmark grading targets, but changes how agents are instructed to verify task requirements.

On all 283 SWE-bench Pro tasks, SP-Fix improves resolution by 9.2 percentage points over the no-library baseline and by 11.3 points over the original SP library. Both improvements are statistically significant. Compared with the baseline, SP-Fix rescues 52 tasks while breaking 26 previously successful tasks. Compared with SP, it rescues 60 tasks while breaking 28. The original SP library performs 2.1 points below the baseline, although this difference is not statistically significant.

The gains are generally larger on tasks with more grading targets. Compared with SP, SP-Fix improves resolution by 2.6 percentage points on the 77 single-target tasks, followed by gains of 6.7, 17.1, and 15.1 points across groups with increasing target counts. A Jonckheere--Terpstra trend test~\cite{jonckheere} on the 266 tasks with published target counts indicates a statistically significant increasing trend ($p=0.037$). However, no individual group of tasks with the same number of grading targets shows a statistically significant improvement after correction for multiple comparisons. These results are consistent with the hypothesis that broader verification is particularly useful when tasks involve multiple requirements.

SP-Fix also increases execution effort on SWE-bench Pro, with a median of 124 tool calls per task, compared with 65 for SP and 39 without a library. However, its resolution gains are generally larger on tasks with more grading targets, while effort relative to the baseline remains broadly stable or decreases. Figure~\ref{fig:phase-profile} shows that SP-Fix sustains testing and verification during longer sessions. This pattern is consistent with broader verification contributing to the gains, although the experiment cannot fully separate its effect from increased execution effort.

SWE-bench Verified provides a contrasting setting, with 69\% of tasks having a single grading target. SP-Fix improves resolution by only 0.2 percentage points over SP, with no statistically significant difference. Both libraries significantly outperform the no-library baseline, by 8.2 and 8.0 points, respectively. Median tool calls also increase only slightly, from 69 to 71. These results are consistent with broader verification providing less additional benefit when task requirements are relatively narrow.

Terminal-bench provides a further test beyond conventional bug fixing, with only 23.0\% of tasks having a single grading target. Using Qwen under CH with the entry skill explicitly invoked, SP-Fix resolves 44.9\% of tasks, compared with 31.5\% without a library, a statistically significant improvement. Its 9.0-percentage-point advantage over the original SP library is not statistically significant. SP-Fix also passes 62\% of individual benchmark tests, compared with 58\% for SP, as shown in Figure~\ref{fig:terminal-scope}.

The Terminal-bench results suggest that requirement tracking may help beyond conventional bug fixing. Agents run their own failing tests in only about 1\% of sessions, while Terminal-bench provides tests for evaluating task completion. SP-Fix's benefit therefore appears more consistent with identifying and tracking task requirements than with stronger adherence to test-first development. However, four SP-Fix sessions end with agents presenting a plan and awaiting approval that the evaluation environment cannot provide, illustrating an unintended consequence of the modified workflow.

\subsection{Limitations and tradeoffs}

The targeted modifications also introduce tradeoffs. AD's routing change increases adherence, while SP-Fix substantially lengthens sessions on SWE-bench Pro and occasionally introduces unwanted behavior. These changes make it difficult to attribute resolution gains to one condition alone. Practitioners should therefore compare modified and original skill libraries, examining task resolution, execution effort, and unintended behavioral changes before adopting a modification.

\rqbox{Targeted modifications can improve skill library effectiveness, but changing agent behavior alone does not guarantee better resolution. Strengthening routing or adherence changes how agents use the libraries without producing significant resolution gains. In contrast, extending verification scope with SP-Fix improves resolution by 11.3 percentage points over the original library on SWE-bench Pro and significantly improves resolution over the no-library baseline on Terminal-bench.}{Skill authors should diagnose whether routing, adherence, or scope limits a library before modifying its instructions. Strengthening an already well-supported condition may add complexity without improving results. New skills should make relevant instructions discoverable, specify the required workflow, and verify all task requirements.}

\section{Discussion}
\label{sec:discussion}

The diagnostic approach informs adoption and improvement decisions, but addressing a diagnosed limitation does not guarantee higher resolution. Because libraries can also increase model input and execution effort, outcome evaluation remains necessary.

\subsection{Assessing task scope before adoption}

Before adopting a library, teams should consider whether its workflow can address the requirements of their development tasks. A workflow focused on one failure may be suitable for a simple bug fix but insufficient for tasks requiring several changes or checks~\cite{swebenchpro,multihunk}. The SP-Fix results support examining whether skills track requirements through implementation and verification, particularly for tasks with multiple grading targets. Practitioners can use issue descriptions and acceptance criteria~\cite{filelocalisation} to identify such tasks and select representative cases for an initial assessment. However, the usefulness of these requirements as indicators of verification scope remains to be established.

\subsection{Diagnosing routing and adherence}

Weak routing can signal difficult-to-discover instructions, as in AD. Teams can inspect execution traces to see whether agents find the relevant skill and reach its verification steps. When routing is strong but adherence is weak, teams should assess workflow clarity and suitability, including whether the required checks are feasible. Qwen and Terminal-bench also suggest that model capability or task mismatch can contribute to low adherence, not merely poor wording.

\subsection{Acting on the diagnosis}

AD and MT change agent behavior without significant resolution gains, whereas SP-Fix improves resolution on SWE-bench Pro. Thus, diagnosis should guide which changes to test, not imply that stronger instructions guarantee success. Comparing modified and original libraries on the same tasks establishes whether a change adds benefit. Teams should also examine rescued and broken tasks, since aggregate resolution can hide offsetting effects.

\subsection{Guidance for skill library authors}

When authoring skills, developers should connect related instructions, distinguish required verification from optional steps, and track requirements through final checks. They can use the Python tool on representative executions before release to identify missed skill calls and skipped checks. Reporting routing, adherence, and scope alongside resolution, rescued and broken tasks, and execution costs can help teams judge whether the workflow works as intended.

\subsection{Limitations of the practical recommendations}

These recommendations remain bounded by our evaluation. Routing and adherence can be measured from execution records, while our empirical scope measure relies on benchmark grading targets that may not be available in practice. Teams may instead need to identify requirements from issue descriptions or acceptance criteria. The Python tool supports examining verification evidence against those requirements, but judging whether that evidence is sufficient may still require manual review. Our targeted modifications cover only three libraries in selected configurations, so broader evaluations are needed to establish how well the approach transfers to other settings.

\section{Threats to Validity}
\label{sec:threats}

Our findings have limitations concerning causal interpretation, generalizability, and measurement.

\textbf{Internal validity.} The associations between routing, adherence, scope, and task resolution do not establish causality. All configurations satisfying the three conditions belong to SWE-bench Verified, so benchmark effects cannot be separated fully from the observed association. The targeted modifications provide additional evidence, but each may affect behaviors beyond its intended condition. Skill-library settings also receive an instruction to use their skills, whereas the no-library baseline does not. Our comparisons therefore measure library deployment with its usage instruction rather than the isolated effect of library content. Each task and setting is evaluated in a single execution, so repeated runs may produce different outcomes and diagnostic measurements. Some settings also lack grading outputs. On SWE-bench Verified, Qwen settings omit up to 44 of 500 tasks from paired analysis. Baseline resolution rates were similar among included and excluded tasks.

\textbf{External validity.} We evaluate three popular skill libraries, three open-weight models, two harnesses, and three benchmarks. The observed associations and benefits of targeted modifications may not generalize to other libraries, models, harnesses, or industrial workflows. Although our Python tool allows practitioners to apply the diagnostic approach to other skill libraries, its usefulness beyond the evaluated settings remains to be established. The undisclosed identity of CH also limits independent reproduction of experiments using this harness.

\textbf{Construct validity.} Our measurements approximate the three diagnostic conditions. Skill invocation indicates routing but does not establish that agents understand or use the instructions. Observing a failing test before the first source edit measures adherence to a particular verification workflow, which may not suit tasks requiring other forms of verification. Benchmark grading-target counts approximate requirement breadth but do not directly measure verification coverage. Our Python tool also supports linking task requirements to verification evidence, although such links do not establish that the requirements were adequately checked. SWE-bench Verified has documented contamination risks~\cite{swebenchillusion}, potentially inflating baseline resolution. CH does not report token counts, so our input-volume ratios are estimated from trajectory text rather than measured token usage. Future work should examine alternative diagnostic measures across different task types.

\section{Related Work}
\label{sec:related}

We relate our diagnostic approach to prior research on skill-library evaluation, refinement, agent harnesses, and verification.

\textbf{Evaluating skill libraries.} Earlier agent systems developed reusable procedural memory and self-correction~\cite{voyager,awm,reflexion,selfdebug}. Recent studies examine whether reusable skills improve agent performance across tasks and execution settings. SkillsBench evaluates curated and self-generated skills across diverse tasks, while SWE-Skills-Bench focuses on software engineering tasks~\cite{skillsbench,sweskillsbench}. Research on skill retrieval and routing examines how agents select skills from large collections~\cite{skillwild,skillrouter,skillflowret}. Other studies investigate skill generation and evolution through benchmarks and automated refinement~\cite{skillflowbench,skilllearnbench,skillgenbench,skillclaw,skillmoo,evoskill,coevoskills,metacontext}. Prior work also examines skill use across harnesses~\cite{skilluse} and utility across model-harness configurations~\cite{skillutility}. 

\textbf{Diagnosing and improving skill effectiveness.} Prior work also examines why skill instructions fail and how they can be improved. Skill-Use distinguishes skill triggering from procedural compliance~\cite{skilluse}. SkillAxe evaluates LLM-authored skills using trigger precision, instruction compliance, and solution-path coverage to guide refinement~\cite{skillaxe}. SkillEvolver iteratively refines skills based on observed failures, including cases where relevant skills are not invoked~\cite{skillevolver}. SkillTriage compares skill-guided executions with reference runs to investigate failures and efficiency regressions~\cite{skilltriage}. Research on downstream skill utility also relates skill content and execution trajectories to task outcomes and authoring practices~\cite{skillutility}.

We examine routing, adherence, and scope jointly across libraries, models, harnesses, and benchmarks, then test targeted modifications against task outcomes. The Python tool makes this evidence-backed diagnosis available to practitioners.

\textbf{Agent harnesses, instructions, and verification.} Agent execution environments also influence task resolution. SWE-agent and Agentless illustrate different levels of agent scaffolding~\cite{sweagent,agentless}, while OpenHands provides an extensible framework for software-development agents~\cite{openhands}. Prior work highlights the role of harness engineering and the importance of controlling or disclosing harness configurations~\cite{harnessdef,harnessdisclosure,sameharness,metaharness,harnessdesign}. Repository instruction files provide another way to guide coding agents~\cite{agentreadmes}, with studies examining their effects on task resolution, inference cost, and instruction adherence~\cite{adherencefactorial,agentsmdeval}.

Benchmark contamination raises concerns about what task success measures~\cite{swebenchillusion}. Prior studies also show that generated tests do not necessarily establish repair correctness~\cite{agenttests,swtbench,swebenchcorrect,swebenchplus}, and that agents can satisfy available checks without meeting intended requirements~\cite{baitbench,specbench}. Our approach distinguishes performed checks from requirement coverage, using grading-target count as a research proxy and testing requirement tracking through SP-Fix.

\section{Conclusion}
\label{sec:conclusion}

Skill libraries can change how coding agents work without consistently improving task resolution. To understand these differences, we propose a diagnostic approach examining routing, adherence, and scope. Across 54 settings, only nine show statistically significant gains, which are more common when all three conditions are sufficiently supported.

We then examine whether these diagnoses can guide improvements. Strengthening routing or adherence changes agent behavior without significant resolution gains, whereas SP-Fix improves resolution by 11.3 percentage points over the original library on SWE-bench Pro. SP-Fix achieved larger gains on tasks with multiple requirements, suggesting that tracking these requirements through verification can help agents resolve more complex tasks.

For practitioners and skill authors, the approach helps identify whether agents reach relevant skills, follow their workflows, and verify task requirements. We provide a Python tool for assessing these conditions and developing new skills from diagnostic evidence before broader evaluations. The tool, execution trajectories, and library modifications are publicly available~\cite{artifact}.

\bibliographystyle{IEEEtran}
\bibliography{skills}

\end{document}